\documentclass[sigplan,screen,nonacm]{acmart}

\author{Jérémy Thibault}
\correspondingauthor
\orcid{0009-0008-5112-3269}
\affiliation{%
  \institution{EPFL}
  \city{Lausanne}
  \country{Switzerland}
}
\email{jeremy.thibault@epfl.ch}

\author{Clément Pit-Claudel}
\orcid{0000-0002-1900-3901}
\affiliation{%
  \institution{EPFL}
  \city{Lausanne}
  \country{Switzerland}
}
\email{clement.pit-claudel@epfl.ch}



\newif\ifdouble\doublefalse

\usepackage{xspace}

\usepackage{langmacros}
\definecolor{srccolor}{HTML}{1B4F9C}
\definecolor{trgcolor}{HTML}{A03A00}

\NewLanguage[Source]{src}{srccolor}{\rmfamily}{%
  \Def\Var[1]{#1}%
  \Def\Let[3]{\kw{let}\kwsp#1 = #2 \kwsp\kw{in}\kwsp #3}%
  \Def\Call[2]{#1(#2)}%
  \Def\Constr[3]{#2^{#1}(#3)}%
  \Def\Thunk[2]{\kw{thunk}\kwsp#1(#2)}%
  \Def\Apply[2]{#1\mathbin{@}(#2)}%
  \Def\Case[3]{#1(#2)\Rightarrow #3}%
  \Def\Br[3]{\mid\Case{#1}{#2}{#3}}%
  \Def\Dflt[1]{\mid \_ \Rightarrow #1}%
  \Def\Elim[4]{%
    \begin{array}[t]{@{}l@{}}
      \kw{match}_{#1}\kwsp #2 \kwsp\kw{with}\\
      \quad\begin{array}[t]{@{}l@{}}#3\\ \Dflt{#4}\end{array}\\
      \kw{end}
    \end{array}}%
  \Def\Eliml[4]{%
    \kw{match}_{#1}\kwsp #2 \kwsp\kw{with}\kwsp #3\kwsp\Dflt{#4}\kwsp\kw{end}}%
}

\NewLanguage[Target]{trg}{trgcolor}{\sffamily}{%
  \Def\Deref[1]{*#1}%
  \Def\Assign[2]{#1 \leftarrow #2}%
  \Def\AssCall[3]{#1 \leftarrow #2(#3)}%
  \Def\Seq[2]{#1 ; #2}%
  \Def\Alloc[1]{\kw{alloc}(#1)}%
  \Def\Free[1]{\kw{free}(#1)}%
  \Def\Return[1]{\kw{return}\kwsp#1}%
  \Def\Ifte[3]{\kw{if}\kwsp#1\kwsp\kw{then}\kwsp#2\kwsp\kw{else}\kwsp#3}%
  \Def\While[2]{\kw{while}\kwsp#1\kwsp\kw{do}\kwsp#2}%
}

\newcommand{\Vint}{\mathsf{Vint}}
\newcommand{\Vptr}{\mathsf{Vptr}}
\newcommand{\hdr}{\mathsf{hdr}}

\newcommand{\rgn}{\mathcal{R}}
\newcommand{\backend}[1]{{\normalcolor\mathcal{B}}(#1)}

\newif\ifdraft\draftfalse%

\newcommand{\RTM}{\textsf{R2M}\xspace}
\newcommand{\lambdaanf}{\(λ_{\texttt{ANF}}\)}
\newcommand{\lambdabox}{\(λ_□\)}

\makeatletter
\DeclareRobustCommand\onedot{\futurelet\@let@token\@onedot}
\def\@onedot{\ifx\@let@token.\else.\null\fi\xspace}

\def\ie{i.e\onedot}
 
\def\etc{etc\onedot} 
\def\wrt{w.r.t\onedot} 
\def\etal{\emph{et al}\onedot}
\makeatother

\usepackage[frozencache]{minted}
\setminted{breaklines}
\setminted{breaksymbolleft=}
\setminted{breaksymbolright=\tiny\ensuremath{\hookleftarrow}}
\setminted{fontsize=\footnotesize}
\setmintedinline{breaklines}
\setmintedinline{fontsize=\small}%

\usepackage{mathpartir}
\usepackage{xfrac}

\usepackage{tikz}
\usetikzlibrary{tikzmark,calc,decorations.pathreplacing}

\usepackage{microtype}
\usepackage{cleveref}

\newtagform{roman}[]()

\let\codestreq\ifstrequal
\newcommand{\codesymif}[4]{\codestreq{\detokenize{#1}}{\detokenize{#2}}{#3}{#4}}
\newcommand{\codesym}[1]{%
  \codesymif{#1}{forall}{\lgcenterin{x}{\(\forall\)}}{%
  \codesymif{#1}{exists}{\lgcenterin{x}{\(\exists\)}}{%
  \codesymif{#1}{fun}{\lgcenterin{x}{\(\lambda\)}}{%
  \codesymif{#1}{\PYGZhy{}\PYGZgt{}}{\lgcenterin{xx}{\(\rightarrow\)}}{%
  \codesymif{#1}{=\PYGZgt{}}{\lgcenterin{xx}{\(\Rightarrow\)}}{#1}}}}}}
\newcommand{\codesymPYG}[2]{\codesymorigPYG{#1}{\codesym{#2}}}
\newcommand{\codesymhook}{\lgmonospace\let\codesymorigPYG\PYG\let\PYG\codesymPYG}
\setminted{formatcom=\codesymhook}
\setmintedinline{formatcom=\codesymhook}

\definecolor{ann0}{HTML}{6E6E6E}
\definecolor{ann1}{HTML}{1B7A3D}
\definecolor{ann2}{HTML}{A03A00}
\definecolor{ann3}{HTML}{1B4F9C}
\definecolor{ann4}{HTML}{6B2D8E}
\colorlet{ann5}{ann1}
\colorlet{ann6}{ann2}
\definecolor{ann7}{HTML}{0E7C86}
\definecolor{ann8}{HTML}{A32A5B}

\definecolor{arg1}{HTML}{1B4F9C}
\definecolor{arg2}{HTML}{A03A00}
\definecolor{arg3}{HTML}{1B7A3D}
\definecolor{arg4}{HTML}{6B2D8E}
\definecolor{arg5}{HTML}{A8730A}
\definecolor{arg6}{HTML}{0E7C86}
\definecolor{arg7}{HTML}{A32A5B}
\definecolor{arg8}{HTML}{4A4A4A}
\makeatletter
\NewDocumentCommand{\anndecl}{O{} m m m}{%
  \edef\ann@hue{#1}\ifx\ann@hue\@empty\edef\ann@hue{#3}\fi
  \protected@write\@auxout{}{\string\newlabel{#2}{{#3#4}{\thepage}{#3#4}{ann.#2}{}}}%
  \protected@write\@auxout{}{\string\newlabel{#2@cref}%
    {{[ann][#3#4][]\string\annrefstyle{\ann@hue}{#3#4}}{[1][\thepage][]\thepage}{}{}{}}}%
}
\makeatother
\newcommand{\annrefstyle}[2]{{\color{ann#1}\textup{(#2)}}}%
\crefformat{ann}{#2#1#3}
\Crefformat{ann}{#2#1#3}
\newcommand{\annbadge}[2]{{\color{ann#1}\scriptsize\textup{(#2)}}}

\newcommand{\annbox}[3]{\tikz[baseline=(n.base)]{%
    \node[draw=ann#1,line width=.4pt,rounded corners=1.5pt,
          inner xsep=2.5pt,inner ysep=2pt](n){#3};}\,\annbadge{#1}{#2}}

\newcommand{\annuline}[3]{%
  \begin{tikzpicture}[overlay,remember picture]
    \draw[ann#1,line width=.7pt]
      ([yshift=-0.7ex]pic cs:#3s) -- ([yshift=-0.7ex]pic cs:#3e);
    \node[anchor=east,inner sep=1.5pt,font=\scriptsize,color=ann#1]
      at ([xshift=-0.2em,yshift=0.5ex]pic cs:#3s) {\textup{(#2)}};
  \end{tikzpicture}}
\newcommand{\annrule}[3]{%
  \begin{tikzpicture}[overlay,remember picture]
    \coordinate (t) at ([xshift=-0.7em,yshift=1.9ex]pic cs:#3s);
    \coordinate (b) at ([xshift=-0.7em,yshift=-0.7ex]pic cs:#3e);
    \draw[ann#1,line width=.9pt] (t) -- (t |- b);
    \node[anchor=east,inner sep=1.5pt,font=\scriptsize,color=ann#1]
      at ([yshift=0.4ex]$(t)!0.5!(t |- b)$) {\textup{(#2)}};
    \end{tikzpicture}}

\begin{document}

\title{Verified Compilation Modulo Custom Type and Function Implementations}

\begin{abstract}
  In order to be run, programs verified in an interactive theorem prover are often extracted to an executable language.
  Existing verified extraction pipelines do not support custom extraction schemes that allow a user to customize the output of extraction, at least in part because their theorems pin the internal implementation of every type.
  To solve this, we propose building compilers that are parameterized by the implementation of the source types, \ie constructors and eliminators.
  We characterize the correctness of such compilers behaviourally: a type is correctly implemented when its values and its eliminator respect a source reduction rule for pattern-matching.
  We apply our technique to two case studies: first, writing a compiler from a simple functional language to CompCert's Clight, and then, extending an existing verified extraction pipeline from Rocq to Malfunction.
\end{abstract}

\maketitle

\section{Introduction}

Program verification has been massively successful~\cite{Leroy_2009,ErbsenPGSC19}, and programs written in Rocq are now regularly deployed and run.
As an example, Rocq's~\cite{Rocq_9_1} standard library contains \mintinline{rocq}{ascii}, a type that represents ASCII characters.
One can write a simple program that sorts a list of such characters, and prove some properties about it, for instance that it preserves the length of the list\footnote{We elide the implementation for the sake of brevity.}:
\begin{minted}{rocq}
Variant bool := true | false.
Variant ascii := Ascii (b0 b1 b2 b3 b4 b5 b6 b7: bool).
Definition compare (c c': ascii): bool :=
  match c, c' with … => … end.
Inductive listAscii := Nil | Cons (c: ascii) (l: listAscii).
Definition sort (l: listAscii): listAscii := … 
Definition length (l: listAscii): nat := …
Theorem sort_length: forall (l: listAscii),
  length (sort l) = length l.
\end{minted}

To run a program that has been verified in Rocq, one typically goes through extraction: a compilation process from Rocq's internal language, Gallina, to a language that can be executed, for instance OCaml.
When targeting OCaml, extraction generates code that is mostly a syntactic conversion of the source.
This can be an issue, because such code is hardly efficient: for instance, the types \mintinline{rocq}{bool} and \mintinline{rocq}{ascii} are extracted as follows:
\begin{minted}{ocaml}
type bool = true | false
type ascii = Ascii of
  (bool * bool * bool * bool * bool * bool * bool * bool)
\end{minted}
It will not have escaped the careful programmer's attention that these types would be much better implemented by OCaml's primitive types \mintinline{ocaml}{bool} and \mintinline{ocaml}{char}, and that the \mintinline{rocq}{compare} function would be much better implemented by OCaml's \mintinline{ocaml}{<=}.

The extraction that Rocq ships with provides a feature to do exactly this: it allows users to specify custom extraction rules that describe how Rocq types and constants should be extracted.
For instance, consider the following snippet:
\begin{minted}{rocq}
Extract Inductive bool => bool ["true" "false"].
Extract Inductive ascii => char
  ["fun (b0, b1, b2, b3, b4, b5, b6, b7) -> …"]
  "fun f c ->
     let (b0, b1, b2, b3, b4, b5, b6, b7) = get_bits c in
     f b0 b1 b2 b3 b4 b5 b6 b7".
Extract Constant compare => "fun x y -> x <= y".
\end{minted}
It states that Rocq's \mintinline{rocq}{bool} should be mapped to OCaml's \mintinline{ocaml}{bool}.
Then, it describes how \mintinline{rocq}{ascii} should be extracted: to the type named \mintinline{ocaml}{char}, with the first function being the implementation of the single constructor \mintinline{rocq}{Ascii}, and the second function being the implementation of pattern-matching on that type.
Last, it also specifies that \mintinline{rocq}{compare} should be extracted specially, directly to the comparison operator.

This feature is heavily used in major projects such as CompCert\footnote{\tiny\url{https://github.com/AbsInt/CompCert/blob/master/extraction/extraction.v}}~\cite{Leroy_2009}, and Jasmin\footnote{\tiny\url{https://github.com/jasmin-lang/jasmin/blob/main/proofs/lang/extraction.v}}~\cite{Almeida_2017}; and the Rocq standard library ships with a module to extract \mintinline{rocq}{nat} to Zarith's large integers\footnote{\tiny\url{https://rocq-prover.org/doc/v9.0/stdlib/Stdlib.extraction.ExtrOcamlNatBigInt.html}}.
Note that even though this feature can be used to realize axioms and parameters, here we focus on the use of this feature to obtain more efficient or idiomatic code.

When it comes to formal guarantees, Rocq's standard extraction is completely trusted (\ie unverified), apart from some pen-and-paper proofs~\cite{Letouzey_PhdThesis}.
Thankfully, in recent years, a lot of effort has been made to build a verified extraction pipeline for Rocq, bringing more trustworthiness to programs extracted from Rocq.
Most notably, CertiRocq~\cite{Meier_2025,anand2017certicoq} extracts Rocq programs to C, and Forster \etal~\cite{Forster_2024}'s verified extraction project turns Rocq programs to Malfunction~\cite{Malfunction}, a formalized frontend for one of OCaml's intermediate representations.

However, these pipelines still do not allow for the aforementioned custom extraction rules, even if those custom implementations were to be verified.
One reason they do not is that their correctness theorem pins the representation of the types in the lower-level language, which precludes custom type implementations.
The more general reason those rules are not supported, including custom function implementations, is that compositional compiler correctness is known to still be a very difficult problem, despite more than a decade of work~\cite{Hur_2011,Neis_2015,Patterson_2019}.

We propose a solution to the problem of building a compiler that supports custom extraction rules, for a functional source language.
Our solution is based on the following observation: all source programs are built by combining together constructors and eliminators, and as a result the correctness of the implementation of these constructors and eliminators is sufficient to obtain the correctness of the compilation of any program.
This is exactly the intuition that justifies the custom extraction rule for implementing a type: users of \mintinline{rocq}{Extract Inductive} only have to provide constructors and eliminators, and do not need to provide any other function, leaving it to the compiler to generate the right implementation.

Then, we make a second observation: when compiling a certain type, there is no reason to choose any particular representation when it comes to correctness.
The only thing that matters is that the extensional behaviours of the value and the primitives (constructors and eliminators) that manipulate them are preserved.
In Rocq, this corresponds to the fact that pattern-matching ``cancels'' constructors, also known as the ι-reduction~\cite{Paulin_Mohring}:
\[
  \begin{aligned}
    &\mathtt{match}~K~v_1~…~v_n~\mathtt{with}~…~\mathtt{|}~K~x_1~…~x_n~\mathtt{=>}~e~…~\mathtt{end}\\
    &\qquad\text{reduces to}~ e[\sfrac{v_1}{x_1},…,\sfrac{v_n}{x_n}]
  \end{aligned}
\]

Following these observations, we describe a way to build and verify a compiler that is parameterized by \emph{custom implementation backends} (CIBs), which put together custom type implementations and custom function definitions.
Such a compiler refers to its CIBs whenever it encounters constructors, eliminators, and when it must compile a function for which a custom body is provided.

The compiler correctness theorem is stated generically with an extensional characterization of correctness: a source expression and its compilation reduce to values related by a \emph{behavioural value relation} that encodes the ι-reduction rule, instead of a \emph{representational value relation} that would describe the layout of compiled values.
The behavioural value relation is fully generic, and the correctness of the compiler is proved once and for all, conditional on the correctness of the CIBs.
Our behavioural value relation is not a standard logical relation, as it only characterizes the fact that the pattern-matching eliminator chooses the correct branch, instead of additionally stating the results of this branch are in the relation.

The correctness of the CIBs is the responsibility of the user or the developer of the CIBs: it amounts to showing the ι-reduction rule holds for every type, and showing the correctness of the custom functions.
For this second task, we found that using the behavioural value relation may result in unpleasant proofs, so individual CIBs may expose a more concrete representational value relation to ease reasoning.
The trick we use is to have our behavioural value relation carry a representational invariant, without using it to prove the correctness of the whole compiler: its use is limited to proving the correctness of the custom functions.

Finally, since our target languages have state, we want our CIBs to be able to mutate their own private memory.
To achieve this, we augment our behavioural value relation with Kripke worlds, following the lead of previous work on the use of Kripke logical relations for mutable state~\cite{Pitts_1998, Ahmed_2009}.
Here, the idea is that CIBs must not mutate memory owned by other CIBs, but are permitted to mutate their own, under the condition that they can reestablish all value relations that previously held.

Following our approach, we build a compiler that resembles the last pass of CertiRocq~\cite{anand2017certicoq}: it goes from a functional source language to CompCert's Clight language~\cite{Blazy_2009,Blazy_2024}.
We build several CIBs for this compiler: in addition to the default one that reproduces CertiRocq's encoding of inductives, we provide a CIB that encodes \mintinline{rocq}{ascii} as C primitive integers, a CIB that encodes lists as contiguous arrays, and a CIB that allocates values within a single large buffer instead of one buffer per value (the idea being that this CIB could be extended in the future with garbage collection).

We also modify an existing verified compiler: the last pass of the verified extraction pipeline from Rocq to Malfunction built by Forster \etal~\cite{Forster_2024}.
In addition to the default CIB, which completely reproduces the results of the existing compiler, we also build a CIB that allocates and mutates the heap, something that was not allowed by the compiler's former theorem for first-order values.

\subsubsection*{Contributions}
\begin{itemize}
  \item We identify a limitation of current verified extraction pipelines, and we propose a novel technique to solve it: a compiler should be parameterized with the implementation of the source types, in terms of constructors and pattern-matching.
  Then, one can prove such a compiler correct using not a representational characterization of correctness, but an extensional (behavioural) one: a type is correctly implemented when pattern-matching on a value of that type selects the right branch.
  \item We develop several extensions that allow us to deal with useful features: for verifying custom functions, we make the value relation carry a representational invariant that we can resurface when needed, and for mutable state, we extend existing Kripke-world techniques.
  \item We demonstrate our technique is practical by building a simple compiler to Clight, by extending an existing verified compiler, and by building several CIBs for both compilers.
\end{itemize}

\subsubsection*{Outline}
In \Cref{sec:key}, we give some background and give a step-by-step account of our compiler correctness theorems, highlighting the key ideas.
In \Cref{sec:ext}, we describe how our technique accounts for custom function implementations via representational invariants and how we deal with mutable state.
In \Cref{sec:compiler-clight} and \Cref{sec:compiler-mf}, we describe our two case studies: first our compiler to Clight, and then our extension of the compiler targeting Malfunction.
We discuss related work in \Cref{sec:related} and conclude by discussing limitations and future work in \Cref{sec:discussion}.

\section{Key Ideas}\label{sec:key}
\subsection{Background on Verified Extraction and its Limits}\label{sec:background}

We start by explaining the key components of the verified extraction pipelines we discussed previously, CertiRocq~\cite{anand2017certicoq}, and the verified extraction from Rocq to Malfunction~\cite{Forster_2024}, which we will call \RTM for short.

Both pipelines have the same goal: starting from some Gallina program, obtain an executable program in a lower-level language with the same behaviour, with strong end-to-end guarantees.
The first few steps are shared: the Gallina program is reified into a language called PCUIC, using MetaRocq's verified reification~\cite{Sozeau_2020}.
That program then undergoes type erasure, using MetaRocq's verified type erasure once again, resulting in a program in \lambdabox{}, an intermediate language without types.

There, the two pipelines diverge: CertiRocq performs a series of transformations through intermediate languages to obtain a program in administrative normal form (ANF) (in the \lambdaanf{} language), before lowering it to Clight; \RTM performs a series of optimizations in \lambdabox{}, then lowers the resulting program directly to Malfunction.
Despite these differences, the languages right before the lowering to the target language in those two pipelines are quite similar: both \lambdabox{} and \lambdaanf{} are untyped functional languages with constructors and pattern-matching, and our ideas apply similarly to both.
For these reasons, we focus on that last compiler pass, which lowers \lambdaanf{} and \lambdabox{} to Clight and Malfunction.

The compiler correctness theorems for both of these passes are similar too.
We reproduce them straight from the existing papers, and annotate them in order to explain them.
\anndecl{m:1a}{1}{a}\anndecl{m:2a}{2}{a}\anndecl{m:3a}{3}{a}\anndecl{m:4a}{4}{a}%
\begin{theorem}[Compiler Correctness for CertiRocq's lowering to Clight, taken directly from~\cite{SavaryBélanger_PhDthesis}]
  The lowering from \lambdaanf{} to Clight is correct:
  \[
    \begin{array}[c]{@{}l@{}}
      \annbox{1}{1a}{\(\cdot \vdash P \Downarrow v\)} \;\wedge\\[4pt]
      \annbox{2}{2a}{\(\mathsf{codegen}_{\Delta,\theta}\, P\)} = s_P \;\wedge\\[4pt]
      \mathsf{init}(m)
    \end{array}
    \;\implies\;
    \begin{array}[c]{@{}l@{}}
      \exists m',\\[2pt]
      \annbox{3}{3a}{\(\cdot,\cdot \vdash s_P, m \Rightarrow^{\epsilon} \cdot, m'\)} \;\wedge\\[4pt]
      \annbox{4}{4a}{\((\cdot, v) \simeq^{\mathrm{val}}_{\theta,m'} \textit{\textbf{targs}}_1\)}.
    \end{array}
  \]
\end{theorem}
Given a \lambdaanf{} program \(P\) that evaluates to \(v\) \cref{m:1a}, its compilation \cref{m:2a} evaluates from an initial memory \(m\) to \(m'\) \cref{m:3a} and the result register \(\textit{\textbf{targs}}_1\) contains a value equivalent to \(v\) under the environment and memory \(m'\) \cref{m:4a}.

\anndecl{m:0b}{0}{b}\anndecl{m:1b}{1}{b}\anndecl{m:2b}{2}{b}%
\anndecl{m:3b}{3}{b}\anndecl{m:4b}{4}{b}%
\begin{theorem}[Compiler Correctness for \RTM{}, taken from~\cite{Forster_2024} and slightly simplified]
The lowering from \lambdabox{} to Malfunction is correct:

\vspace{0.2em}
\par\noindent\begin{minipage}{\linewidth}
\begin{minted}[escapeinside=@@,xleftmargin=1.2em]{rocq}
@\tikzmark{g0s}@Variable t: term.
Variables (i: inductive) (u: Instance.t) (args: list PCUICAst.term).
Variable fo: firstorder_ind Σ (firstorder_env Σ) i.
Variable typing: Σ ; [] ⊢ t : mkApps (tInd i u) args.@\tikzmark{g0e}@

@\tikzmark{g1s}@Variable v: term.
Variable v_red: Σ ; [] ⊢ t ⇝∗ v.
Variable v_irred: ∀ t', ( Σ ; [] ⊢ v ⇝ t' ) → ⊥.@\tikzmark{g1e}@

Theorem verified_malfunction_pipeline_theorem:
∀ (h: heap),
@\tikzmark{g3s}@eval Σ' empty_locals
  h @\tikzmark{s2b}@(compile_malfunction_pipeline t typing)@\tikzmark{e2b}@
  h @\tikzmark{s4b}@(compile_value_mf Σ v)@\tikzmark{e4b}@.@\tikzmark{g3e}@
\end{minted}
\annrule{0}{0b}{g0}\annrule{1}{1b}{g1}\annrule{3}{3b}{g3}%
\begin{tikzpicture}[overlay,remember picture]
  \draw[ann2,line width=.7pt] ([yshift=-0.7ex]pic cs:s2b) -- ([yshift=-0.7ex]pic cs:e2b);
  \node[anchor=west,font=\scriptsize,color=ann2,inner sep=1pt]
    at ([yshift=-0.1ex]pic cs:e2b) {\textup{(2b)}};
  \draw[ann4,line width=.7pt] ([yshift=-0.7ex]pic cs:s4b) -- ([yshift=-0.7ex]pic cs:e4b);
  \node[anchor=west,font=\scriptsize,color=ann4,inner sep=1pt]
    at ([yshift=-0.1ex]pic cs:e4b) {\textup{(4b)}};
\end{tikzpicture}
\end{minipage}\par
\end{theorem}
Similarly, given a well-typed \cref{m:0b} \lambdabox{} term that reduces to a value \mintinline{rocq}{v: term} \cref{m:1b}, its compilation \cref{m:2b} evaluates to a value without changing the heap \cref{m:3b}, and this value is exactly the compilation of the source result \mintinline{rocq}{v} \cref{m:4b}.

Importantly, both theorems heavily depend on the value relation that appears as a conclusion in the theorem: for CertiRocq, it is \(\simeq^{\mathrm{val}}_{\theta,m'}\), and for \RTM, it is being equal to \mintinline{rocq}{compile_value_mf Σ} applied to the source value.

\begin{figure}[h]
\anndecl{v:5a}{5}{a}\anndecl{v:6a}{6}{a}%
\begin{mathpar}
\inferrule*[right=\textsc{VR\_UCON}]
  { }
  {(c,\,\cdot) \simeq^{\mathrm{val}}_{\theta,m} \annbox{5}{5a}{\(\Vint\;(\hdr_\Delta\; c)\)}}
\\
\inferrule*[right=\textsc{VR\_BCON}]
  { m[b, o-8] = \annbox{5}{5a}{\(\Vint(\hdr_\Delta\; c)\)} \\
    \annbox{6}{6a}{\(\left(\forall v_i \in \vec{v}.\;
      m[b, o + (i \times 8)] = v_i^{7}
      \wedge v_i \simeq^{\mathrm{val}}_{\theta,m} v_i^{7}\right)\)} }
  {(c,\,\vec{v}) \simeq^{\mathrm{val}}_{\theta,m} \Vptr\; b\; o}
\end{mathpar}
\caption{Value relation for CertiRocq's inductives, from~\cite{SavaryBélanger_PhDthesis}. Constructors can be either boxed or unboxed, depending on their arity.}\label{fig:certirocq-valrel}
\end{figure}
The relation \(\simeq^{\mathrm{val}}_{\theta,m'}\) is defined by the rules in \Cref{fig:certirocq-valrel}, and one can see that it completely pins the representation of constructors in Clight: \textsc{VR\_UCON} describes how an unboxed constructor (of arity 0) must be compiled to a specific integer (a tag unique to that constructor)~\cref{v:5a}, and \textsc{VR\_BCON} describes how a boxed constructor must be compiled to a pointer pointing to an array, with the tag being stored at the beginning of the array~\cref{v:5a}, and with the rest of the array containing values related one-to-one to the arguments of the constructor~\cref{v:6a}.

\begin{figure}[h]
\anndecl{v:5b}{5}{b}\anndecl{v:6b}{6}{b}%
\begin{minted}[escapeinside=@@]{rocq}
Fixpoint compile_value_mf Σb (t: term): MF.value :=
  match t with
  | tConstruct i m [] =>
    match lookup_constructor_args Σb i with
    | Some num_args =>
        let index := (* elided *) in
        @\tikzmark{sA}@value_Int (Malfunction.Int, BinInt.Z.of_nat index)@\tikzmark{eA}@
    | None => fail "inductive not found"
    end
  | tConstruct i m args =>
    match lookup_constructor_args Σb i with
    | Some num_args =>
        let index := (* elided *) in
        Block (@\tikzmark{sB}@utils_array.int_of_nat index@\tikzmark{eB}@,
               @\tikzmark{sC}@map (compile_value_mf Σb) args@\tikzmark{eC}@)@\tikzmark{eL}@
    | None => fail "inductive not found"
    end
  | _ => not_evaluated
  end.
\end{minted}
\begin{tikzpicture}[overlay,remember picture]
  \draw[ann5,line width=.6pt] ([yshift=-0.6ex]pic cs:sA) -- ([yshift=-0.6ex]pic cs:eA);
  \node[anchor=west,font=\tiny,color=ann5,inner sep=2pt]
    at ([yshift=0.2ex]pic cs:eA) {\textup{(5b)}};
  \draw[ann5,line width=.6pt] ([yshift=-0.6ex]pic cs:sB) -- ([yshift=-0.6ex]pic cs:eB);
  \draw[ann6,line width=.6pt] ([yshift=-0.6ex]pic cs:sC) -- ([yshift=-0.6ex]pic cs:eC);
  \node[anchor=west,font=\tiny,color=ann5,inner sep=2pt]
    at ([xshift=4pt,yshift=0.2ex]pic cs:eB) {\textup{(5b)}};
  \node[anchor=west,font=\tiny,color=ann6,inner sep=2pt]
    at ([yshift=0.2ex]pic cs:eL) {\textup{(6b)}};
\end{tikzpicture}
  \caption{Simplified definition of \mintinline{rocq}{compile_value_mf}, adapted from~\cite{Forster_2024}'s development}\label{fig:compile-value-mf-def}
\end{figure}
Similarly, the main component of \mintinline{rocq}{compile_value_mf} is given in \Cref{fig:compile-value-mf-def}, and it also pins the representation of constructors in Malfunction: unboxed constructors (of arity 0) are represented by a tag~\cref{v:5b}, and boxed constructors are represented by an array containing a tag~\cref{v:5b} and values related to the constructor arguments~\cref{v:6b}.

We see right away why one cannot prove the same theorem for custom type extraction rules: the custom type implementations simply do not satisfy these relations.
It is particularly clear in the case of \RTM{}: \mintinline{ocaml}{char} is simply never the result of \mintinline{rocq}{compile_value_mf}, so the extraction we described previously is plain impossible with this theorem.

Now, one could think that compiler correctness with custom function implementations should still be achievable as long as the representation of the types does not change.
This intuition is correct: one can build a compiler that is compositionally correct, and it would give whole program guarantees, as long as there are correctness proofs for the custom implementations.

Yet, despite more than a decade of research in compositional compiler correctness~\cite{Benton_2009,Hur_2011,Hur_2012,Neis_2015,Stewart_2015,Song_2019,Koenig_2021}, the question of how to build and verify a compositionally correct compiler is still not settled.
In practice, it is particularly arduous to implement most of these techniques in a proof assistant, requiring long sustained proof efforts of several person-years and massive developments in the tens of thousands of lines.
In fact, Patterson and Ahmed~\cite{Patterson_2019} survey these various attempts, and highlight the difficulty of even defining compositional compiler correctness.

Our solution fits in this line of research: we propose using a value relation that characterizes correct compilers to be the ones that respect pattern-matching.

\subsection{A Behavioural Value Relation for Compiler Correctness}

If we do not use a representational value relation, what can we then use?
Early work by Benton~\cite{Benton_2006,Benton_2007,Benton_Tabareau_2009,Benton_2009} gives us the principle to go by: the value relation we use must be \emph{extensional} instead of \emph{intensional}, so as to not restrict what the code does internally.
The idea is also related to that of semantic typing~\cite{Timany_2024}: a type is not a syntactic property describing the shape of the values of that type, but indeed a semantic property describing the behaviour of these values.

Looking at the two relations described earlier, we see plainly that they are very intensional and syntactic: \(\simeq^{\mathrm{val}}_{\theta,m'}\) is inductively defined over the structure of the source value, and \mintinline{rocq}{compile_value_mf} is a pure syntactic transformation of the source value.\footnote{In fact, in the case of \RTM, this relation is so syntactic that the theorem we gave only applies to values of a first-order datatype, and the authors must resort to a more semantic approach in terms of realizability to state the theorem for first-order functions.}

So, what can we use to characterize behaviourally the relation between source and target values?
We focus on inductive types, because they suffice to showcase our solution, and already lead to meaningful results.
We leave the discussion on closures for later, but the gist of it is that the closures we consider can be handled like inductives, because they only refer to named functions.

For the rest of the section, we discuss our technique informally in order to distill the key insights and ideas.
To do so, we consider an expression-based source language with inductive types and pattern-matching, and its big-step operational semantics written \(\src{σ \vdash e \Downarrow v}\), with \(\src{σ}\) being an environment that maps variables to values (with \(\src{ε}\) being the empty environment and with substitution-like notations like \(\src{σ[\sfrac{v}{x}]}\) denoting updates to the environment).
We are going to compile that language to some target language.
The details of this language mostly do not matter in this section, but we are going to assume it has some small-step operational semantics using an environment \(\trg{Σ}\) mapping variables to values (with \(\trg{ε}\) being the empty environment and with substitution-like notations like \(\trg{Σ[\sfrac{v}{x}]}\) denoting updates to the environment), written \(\trg{(Σ, e) \rightarrow (Σ', e')}\), meaning \(\trg{e}\) in \(\trg{Σ}\) steps to \(\trg{e'}\) and updates the environment to \(\trg{Σ'}\).\footnote{We use both colors and font to distinguish both languages.}
We write \(\trg{\rightarrow^{*}}\) for the reflexive transitive closure of this relation.
Note that this setup is chosen for clarity and simplicity, but our work is not restricted to it. 
Also note that our environment \emph{does not} model state: it is purely about keeping track of free variables.
We discuss the case of state in \Cref{sec:mutable}. 

In the source, values of inductive types are of the form \(\src{v} = \src{C~v_1~…~v_n}\), where \(\src{C}\) is a constructor applied to some arguments.
The key operation one can do on a value of an inductive type is to pattern-match on it: look at what constructor it is, and decide what to execute next based on that, binding some free variables to the arguments in the process.
The reduction rule that describes this behaviour is called ι-reduction:
\begin{mathpar}
  \inferrule[ι-reduction]{
    \src{σ \vdash e \Downarrow C~v_1~…~v_n} \\
    \src{b_k} \text{ is } \src{C~x_1~…~x_n \Rightarrow e'} \\
    \src{σ[\sfrac{v_1}{x_1}, …, \sfrac{v_n}{x_n}] \vdash e' \Downarrow v}
  }{
    \src{σ \vdash \kw{match}\kwsp e : τ\kwsp\kw{with}\kwsp b_1 \mid … \mid b_m \Downarrow v}
  }
\end{mathpar}
We make the assumption throughout that the patterns we manipulate are well-formed: each branch corresponds to one and only one constructor of the type \(\src{τ}\).
We also assume pattern-matching fails on type mismatches, so we only ever reason about well-typed programs and terminating non-stuck executions.
This is fully appropriate in our setting, because our programs are safe and terminating (they are compiled down from Rocq).

Now, let us imagine an arbitrary compiler \(\comp{·}{}\) that compiles pattern-matching in the following way:
\[
  \comp{\kw{match}\kwsp e:τ \kwsp\kw{with}\kwsp b_1 \mid … \mid b_m}{}
  = \trg{\mathbb{E}}\left(\comp{e}{},\comp{b_1}{},…,\comp{b_m}{}\right)
\]
where \(\trg{\mathbb{E}}\) is how this compiler compiles pattern-matching: \(\trg{\mathbb{E}}\) takes as arguments the scrutinee (what is pattern-matched upon) and the list of possible branches, and generates the code corresponding to this pattern-matching instance.

We can use this compiler to define a simple behavioural value relation.
\begin{definition}[Behavioural value relation \(\sim\)]
  A source value \(\src{v} = \src{C~v_1~…~v_n}\) is related to a target value \(\trg{w}\), written \(\src{v} \sim \trg{w}\), when there exist some target values \(\trg{w_1,…,w_n}\) pointwise related to \(\src{v_1,…,v_n}\), such that for any branches \(\src{b_1, …, b_m}\), if \(\src{b_k} = \src{C~x_1~…~x_n \Rightarrow e}\), then for any environment \(\trg{Σ}\):
  \[
    \trg{(Σ, \mathbb{E}\left(w,\comp{b_1}{},…,\comp{b_m}{}\right)) \rightarrow^{*} (Σ[\sfrac{w_1}{x_1},…,\sfrac{w_n}{x_n}], \comp{b_k}{})}.
  \]
\end{definition}
Essentially, this definition says that a value of an inductive type and a target value are ``the same'' when they take the ``same'' branch when pattern-matched upon, binding related arguments.

Taking again the example of \mintinline{rocq}{ascii} implemented as \mintinline{ocaml}{char} from before, what this really means is that the 8 fields of an \mintinline{rocq}{ascii}, or rather values related to them, \ie the 8 bits of the \mintinline{ocaml}{char}, have been extracted and stored in the variables where the branch expects to find them.
When that branch then runs, it can perform the same operations it would on each individual field, without care for how the \mintinline{rocq}{ascii} was represented.

Type implementations must bind all arguments, even ones that end up being trivial.
For instance, consider the type \mintinline{rocq}{foo := Foo: unit -> nat -> foo}.
It may be tempting to drop the \mintinline{rocq}{unit} element, yet such an implementation wouldn't be right: the branch's code is not under the control of the pattern-matching implementation, and such code could try to access the \mintinline{rocq}{unit} value.

This behavioural value relation does not enforce any structure on the target value, and it does so by involving the behaviour of the compiler on pattern-matching.
In particular, for our custom implementations, we will make \(\trg{\mathbb{E}}\) depend on the type being eliminated, and instantiate \(\trg{\mathbb{E}}\) with the custom pattern-matching eliminators of that type.

Finally, the relation is well-founded: the recursive occurrence of the relation only appears for sub-values of the source value.
This saves us from having to use step-indexing.

\subsection{A Compiler Parameterized by Type Implementations}
In the previous section, we have defined a behavioural value relation.
In this section, we will now construct a compiler that is parameterized by the implementation of the source types, and show how we can derive the correctness of the entire compiler, stated in terms of this new relation, from the correctness of the implementation of each individual type.

The compiler is parameterized by two families we call \emph{implementations}, \(\trg{\mathbb{C}}\) and \(\trg{\mathbb{E}}\), giving \(\comp{·}{\trg{\mathbb{C}},\trg{\mathbb{E}}}\).

\(\trg{\mathbb{E}}\) plays the same role as in the previous section, but this time we index it with a source type: \(\trg{\mathbb{E}^{\src{τ}}}\) is the implementation of pattern-matching for type \(\src{τ}\).
Like before, \(\trg{\mathbb{E}^{\src{τ}}}\) takes as arguments a scrutinee and a list of branches, and generates the code of that pattern-matching instance.

\(\trg{\mathbb{C}}\) is new, and is indexed by a constructor name: \(\trg{\mathbb{C}_{\src{C}}}\) is the implementation of constructor \(\src{C}\).
\(\trg{\mathbb{C}_{\src{C}}}\) takes a list of arguments, and generates the code that applies the constructor \(\src{C}\) to these arguments.

The compiler compiles the source like a standard compiler would, with one major difference: whenever it ought to compile an expression that has the shape \(\src{C~e_1~…~e_n}\), it does so by calling \(\trg{\mathbb{C}}\), and whenever it ought to compile pattern-matching, it does so by calling \(\trg{\mathbb{E}}\):
\begin{align*}
  \comp{C~e_1~…~e_n}{\trg{\mathbb{C}},\trg{\mathbb{E}}}
  &= \trg{\mathbb{C}_{\src{C}}} \left(\comp{e_1}{\trg{\mathbb{C}},\trg{\mathbb{E}}},…,\comp{e_n}{\trg{\mathbb{C}},\trg{\mathbb{E}}}\right) \\
  \comp{\begin{aligned}&\kw{match}\kwsp e:τ \kwsp\kw{with}\\&\quad b_1 \mid … \mid b_m\end{aligned}}{\trg{\mathbb{C}},\trg{\mathbb{E}}}
  &= \trg{\mathbb{E}^{\src{τ}}}\left(\comp{e}{\trg{\mathbb{C}},\trg{\mathbb{E}}},\comp{b_1}{\trg{\mathbb{C}},\trg{\mathbb{E}}},…,\comp{b_m}{\trg{\mathbb{C}},\trg{\mathbb{E}}}\right)
\end{align*}

Now, we want to prove that the compiler is correct, using the behavioural value relation.
To do so, we may proceed as usual, for instance by induction on the derivation of the source evaluation, but without additional assumptions we are immediately stuck in the two interesting cases: constructors and pattern-matching.
Obviously, compiler correctness does not hold for arbitrary \(\trg{\mathbb{E}}\) and \(\trg{\mathbb{C}}\), but the question remains of what to prove about these implementations: we must prove something that is strong enough to let us prove compiler correctness, but at the same time, it must be provable without referencing the rest of the compiler.
Indeed, we need to be able to separate the reasoning for different types if necessary.
For a concrete example, consider the types \(\src{\tn{ascii}}\) and \(\src{\tn{list}}\): they both admit different implementations that are equally valid.
Hence, the reasoning about \(\src{\tn{list}}\) should not depend on what implementation was chosen for \(\src{\tn{ascii}}\), despite the fact that lists can contain characters!

The solution is simple to state: one has to prove that the implementation of a constructor builds a value that is related to the source value by the behavioural value relation, assuming it is passed expressions that evaluate to target values that are themselves pointwise related with the source arguments.
We call this the correctness of the implementation of a constructor.
\begin{definition}[Correctness of the implementation of a constructor]
  A constructor \(\src{C}\) is correctly implemented by \(\trg{\mathbb{C}_{\src{C}}}\) when, for any source value \(\src{C~v_1~…~v_n}\), any target expressions \(\trg{e_1,…,e_n}\), and any \(\trg{Σ}\), if for every \(i\), \(\trg{(Σ, e_i) \rightarrow^* (Σ_i, w_i)}\) for some \(\trg{w_i}\) with \(\src{v_i} \sim \trg{w_i}\), then there exist \(\trg{Σ'}\) and \(\trg{w}\) such that:
  \[
    \trg{(Σ, \mathbb{C}_{\src{C}}\left(e_1,…,e_n\right)) \rightarrow^* (Σ', w)}
  \]
  with \(\src{C~v_1~…~v_n} \sim \trg{w}\).
\end{definition}

Assuming this of the implementations, we obtain the compiler correctness theorem:
\begin{theorem}[Correctness of the compiler]
  For any source expression \(\src{e}\) that evaluates to \(\src{v}\),
  its compilation evaluates to a value behaviourally related to \(\src{v}\):
  \[
    \forall \src{e}\,\src{v}.~\src{ε \vdash e \Downarrow v} \implies \exists \trg{w}\,\trg{Σ}.~\trg{(ε,\comp{e}{\trg{\mathbb{C}},\trg{\mathbb{E}}}) \rightarrow^* (Σ, w)} \wedge \src{v} \sim \trg{w}.
  \]
\end{theorem}
\begin{proof}
The proof is standard: we generalize to arbitrary environments that map the same variables to related values, and we proceed by induction on the source derivation.
The interesting cases are the ones for constructors and pattern-matching.
For constructors, we use the correctness of the implementation to obtain that the constructed values are related.
For pattern-matching, since the source and target scrutinees are related, we know by unfolding the definition of \(\sim\) that we step to the same branch.
Then, since \(\sim\) tells us all the argument variables are bound to related values, we can apply the induction hypothesis on the execution of that branch, and we obtain the result we need.
\end{proof}

One objection one could have is that the semantic content of this theorem is not obvious: the compiler appears to be proved against itself, in the sense that the value relation mentions the compiler.
This is true, but in \Cref{sec:invariant}, we will see that we can easily add one intensional component to the value relation, that lets us recover a representational characterization of correctness.

We have now seen how to build a compiler parameterized on type implementations, how to state its correctness, and how to prove it.
In order to make this more practical, we describe, in the next section, a couple of additional features that will be used in our two case studies.

\section{CIBs, Custom Functions, and Mutable State}\label{sec:ext}

It is sometimes useful to regroup several type implementations together, when they share some resources, for instance.
Hence, we regroup our custom type implementations (and later, custom functions) in what we call custom implementation backends (CIBs).
We enforce that only one CIB controls each type, at most, and we use \(\backend{·}\) (for ``backend'') to obtain the CIB for a value or a type.

In practice, in our two compilers, we implemented a \texttt{Default} CIB, which is a standard representation of inductive types similar to the ones described in \Cref{fig:certirocq-valrel} and \Cref{fig:compile-value-mf-def}.
Our other CIBs are implemented as functors from CIBs to CIBs that manage some specific types, and default to their argument for the other types.

Now, we describe two other features that we use in our compilers.

\subsection{Verifying Custom Functions and Representational Invariants}\label{sec:invariant}

An important feature of Rocq's extraction mechanism is the ability to customize the implementation of any constant, and in particular of functions.
Its necessity is clear from the \mintinline{rocq}{ascii} example: if we implement \mintinline{rocq}{ascii} as a primitive character, then the comparison function should become much simpler: instead of using the custom eliminator to undo the packing, comparing two characters should just be \mintinline{ocaml}{<=}.
Another example would be that of lists: one could decide to implement lists not as simple linked lists, but as linked lists that store one more integer, the remaining length of the list.
This makes writing a custom \mintinline{rocq}{length} function simple: it should just read the length field and return its value instead of traversing the entire list.

Supporting custom functions in our compiler is simple: we add one more parameter, \(\trg{\mathbb{F}}\), that maps function names to custom function bodies.
Then, to prove our compiler correct again, we need a single property of these functions, which is that custom functions take related inputs to related outputs.
\begin{definition}[Correctness of the implementation of a function]
  A function \(\src{f}\) with body \(\src{e}\) and arguments \(\src{x_1,…,x_n}\) is correctly implemented by \(\trg{\mathbb{F}}\) when, for any source arguments \(\src{a_1,…,a_n}\) pointwise related to target arguments \(\trg{d_1,…,d_n}\),
  \begin{align*}
    \forall \src{v}.~ &\src{ε[\sfrac{a_1}{x_1},…,\sfrac{a_n}{x_n}] \vdash e \Downarrow v} \implies\\
    \exists \trg{Σ}\,\trg{w}.~ &\trg{(ε[\sfrac{d_1}{x_1},…,\sfrac{d_n}{x_n}], \mathbb{F}(\src{f})) \rightarrow^* (Σ, w)}
  \end{align*}
  with \(\src{v} \sim \trg{w}\).
\end{definition}

Even though it suffices to prove correctness, verifying an actual function to satisfy this is cumbersome.
Indeed, consider how one would verify \mintinline{ocaml}{<=}.
It takes two arguments, which we know are related to the source \mintinline{rocq}{ascii} type behaviourally.
We can use this fact by crafting pattern-matching gadgets to read each of the bits: \mintinline{rocq}{match c with | Ascii b0 _ _ _ _ _ _ _ => b0}, \mintinline{rocq}{match c with | Ascii _ b1 _ _ _ _ _ _ => b1}, \etc, and by applying the definition of \(\sim\) to each of those, we may obtain the individual bits making up the characters.
We can then prove the equivalence with the source \mintinline{rocq}{compare}.
We must finally prove that the resulting values are related, and here again, we must prove it behaviourally.
Since \mintinline{ocaml}{<=} does not use a constructor, we must in fact redo the same proof as the one that was done when verifying the \mintinline{ocaml}{true} and \mintinline{ocaml}{false} constructors!

This situation is already very unfortunate, but it is in fact worse: one cannot prove the correctness of the other example, the custom \mintinline{rocq}{length}, at all!
Indeed, suppose we have a source and a target value of type \mintinline{rocq}{list} that are behaviourally related.
How can we state that the length field in the target value is equal to the actual length of the list?
We cannot!
While we could craft a gadget that returns the length of the list, we have no invariant that tells us that what's stored in the length field is the length of the list we'd obtain this way.

If only we had a representational value relation, these limitations would not be there and we would have no trouble at all proving any of these two functions correct.
Our solution is to incorporate a bit of this representational value relation in our framework, by having the behavioural value relation also carry an \emph{invariant}.

Formally, this amounts to having each CIB define, for each type, an invariant \(I_{\src{τ}}\).
Then, the definition of \(\sim\) is changed to incorporate this invariant: for \(\src{v} \sim \trg{w}\) to hold, the invariant \(I_{\src{\tau}}~\src{v}~\trg{w}\) must also hold.
Each CIB is then responsible for defining the right invariant, one that is good enough to verify all the custom functions one wants to use.
For instance, the invariant for characters is that \mintinline{ocaml}{char} is the packed representation of \mintinline{rocq}{ascii}, and the invariant for lists is that the length field always contains the length of the source list.

To verify the functions above, we can then use these invariants:
\begin{itemize}
  \item since the arguments are related by \(\sim\), we conclude that they satisfy the invariant;
  \item we use the invariants to reason intensionally about what the custom function does;
  \item we prove that the results are behaviourally related, and we conclude.  \end{itemize}
To prove the last step, a possible solution is to prove that the results are related by the invariant of their type, and then, by an additional lemma about this invariant, prove that this implies they are behaviourally related.
However, note that such a lemma might not always be needed, for instance if no custom function ever returns something of that type.

In summary, these invariants need to be \emph{sound}, in the sense that constructors must produce values satisfying the invariants.
However, they do not need to be \emph{complete}: while it may be useful if the invariant implies the behavioural value relation, it is not necessary for correctness to hold in many cases.
This means that the invariant that is always true can always be used.

We discuss one last use case of these invariants: giving an alternative formulation of the compiler correctness theorem.
Since the compiler correctness theorem is stated in terms of the behavioural value relation, it is always possible to recover the invariant from it, and expose it as an alternative characterization of correctness.
We do this for instance for the \texttt{Default} CIBs of our compilers: we set the invariants of the \texttt{Default} CIBs to be a representational value relation (something similar to \(\simeq^{\mathrm{val}}_{\theta,m'}\) for our CertiRocq-inspired compiler, and \mintinline{rocq}{compile_value_mf} for our extension of \RTM).
This shows that our compilers completely subsume the non-parameterized versions.

\subsection{Mutable State}\label{sec:mutable}

Despite our source language being pure, the last feature we are interested in is the use of mutable state in the target.
Impurity can be a desirable feature for some CIBs, because it allows more efficient and more natural implementations, even of functional types.
For instance, hash-consing~\cite{Filliâtre_2006} is an implementation technique for functional datatypes that makes use of mutable state: all the values of the datatype are stored in a hash table, and when constructing a value, if it already exists in the hash table, return a pointer to it.
This saves on memory, because identical values are only allocated once, and it also makes checking for equality fast: checking for equality amounts to comparing pointers, instead of performing a traversal of the data structure.
Monniaux~\cite{Monniaux_2024} identifies hash-consing as essential to making static analyses and compilers fast, and explicitly suggests using Rocq's custom extraction mechanism to replace constructors with ``smart constructors'' which perform hash-consing.

We augment our target language with a notion of memory, locations \(\trg{\ell}\), and operations \(\trg{\Alloc{·}}\), \(\trg{\Free{·}}\),  \(\trg{\Assign{·}{·}}\), and \(\trg{\Deref{·}}\) (dereference) that manipulate the memory and locations.
The state now carries a memory \(\trg{m}\), and the new small-step judgment is \(\trg{(m, Σ, e) \rightarrow (m', Σ', e')}\).

The value relation must now depend on the memory.
Let us describe a first naïve attempt at updating the definition, and why it fails.
\begin{definition}[First attempt at the value relation in the presence of state]
  A source value \(\src{v} = \src{C~v_1~…~v_n}\) of type \(\src{τ}\) is related to a target value \(\trg{w}\) at memory \(\trg{m}\), written \(\src{v} \sim_{\trg{m}} \trg{w}\), when there exist some target values \(\trg{w_1,…,w_n}\) pointwise related to \(\src{v_1,…,v_n}\), such that for any branches \(\src{b_1, …, b_m}\), if \(\src{b_k} = \src{C~x_1~…~x_n \Rightarrow e}\), then for any environment \(\trg{Σ}\):
  \[
    \trg{(m, Σ, \mathbb{E}^{\src{τ}}\left(w,\comp{b_1}{},…,\comp{b_m}{}\right)) \rightarrow^{*} (m, Σ[\sfrac{w_1}{x_1},…,\sfrac{w_n}{x_n}], \comp{b_k}{})}.
  \]
\end{definition}

The issue with this definition is in the quantification over \(\trg{m}\): when the value \(\trg{w}\) is created, at memory \(\trg{m}\), the property holds.
However, in the proof of correctness, when we want to use this definition, the memory might have changed.

The standard solution is to quantify over future memories: for any memory \(\trg{m'}\) that extends \(\trg{m}\) (both memories agree on everything defined in \(\trg{m}\), but \(\trg{m'}\) can have new entries), we have:
\[
  \trg{(m', Σ, \mathbb{E}^{\src{τ}}\left(w,\comp{b_1}{},…,\comp{b_m}{}\right)) \rightarrow^{*} (m', Σ[\sfrac{w_1}{x_1},…,\sfrac{w_n}{x_n}], \comp{b_k}{})}.
\]
With this definition, which universally quantifies over \(\trg{m'}\), we can now finish the proof.

Yet, this comes with a strong condition: since \(\trg{m'}\) must extend \(\trg{m}\), it is impossible to mutate memory that is already allocated, and so one has to prove that every constructor and eliminator implementation only allocates, never mutates or frees memory.
Thus, this definition directly prevents us from implementing many examples we care about, such as hash-consing.

Our solution is to introduce Kripke worlds in the style of Pitts and Stark~\cite{Pitts_1998}, Ahmed \etal~\cite{Ahmed_2009}, and Iris~\cite{Jung_2018}.
Our worlds are pairs \(\trg{(\rgn, m)}\) where \(\trg{\rgn}\) associates each live memory location to the CIB that owns it, and \(\trg{m}\) is a memory.
The intuition behind them is that if \(\trg{\rgn(\ell)} = \mathtt{B}\), then only the operations for types implemented by CIB \(\mathtt{B}\) are allowed to change what is located at location \(\trg{\ell}\).
We define future worlds for a specific CIB as all the worlds in which the memory belonging to CIB \(\mathtt{B}\) has not changed, and that locations never change owner:
\begin{definition}[Future world for CIB \(\mathtt{B}\)]\label{def:future-world}
  We say that \(\trg{(\rgn',m')}\) is a future world of \(\trg{(\rgn,m)}\) for CIB \(\mathtt{B}\), written \(\trg{(\rgn, m) ≤_{\normalcolor\mathtt{B}} (\rgn', m')}\) when:
  \begin{align*}
    \forall \trg{\ell}.~\trg{\rgn(\ell)} = \mathtt{B} &\implies \trg{m~\ell} = \trg{m'~\ell}\\
    \forall \trg{\ell}\,\mathtt{B'}.~\trg{\rgn(\ell)} = \mathtt{B'} &\implies \trg{\rgn'(\ell)} = \mathtt{B'}
  \end{align*}
\end{definition}

We can finally update our definition of the value relation to use these worlds\footnote{This definition stops pattern-matching implementations from updating memory; we could generalize the definition slightly, but our current CIBs do not need it at the moment.}:
\begin{definition}[Behavioural value relation in the presence of state]
  A source value \(\src{v} = \src{C~v_1~…~v_n}\) of type \(\src{τ}\) is related to a target value \(\trg{w}\) at world \(\trg{(\rgn, m)}\), written \(\src{v} \sim_{\trg{(\rgn, m)}} \trg{w}\), when there exist some target values \(\trg{w_1,…,w_n}\) pointwise related at world \(\trg{(\rgn, m)}\) to \(\src{v_1,…,v_n}\) such that, for any branches \(\src{b_1, …, b_m}\), if \(\src{b_k} = \src{C~x_1~…~x_n \Rightarrow e}\), then for any environment \(\trg{Σ}\), and any future world \(\trg{(\rgn',m') ≥_{\backend{\src{v}}} (\rgn,m)}\),
  \[
    \trg{(m', Σ, \mathbb{E}^{\src{τ}}\left(w,\comp{b_1}{},…,\comp{b_m}{}\right)) \rightarrow^{*} (m', Σ[\sfrac{w_1}{x_1},…,\sfrac{w_n}{x_n}], \comp{b_k}{})}.
  \]
\end{definition}

Finally, we must change the definition of the correctness of the implementation of a constructor to account for state: after executing a constructor, memory locations should not change owner, and the value relations that already held must continue to hold.
To capture this, we define the notion of \emph{world preservation}.

\begin{definition}[World preservation]
  World \((\trg{\rgn', m'})\) preserves world \((\trg{\rgn,m})\) when:
  \begin{align*}
    &\forall \trg{\ell}\,\mathtt{B}.~\trg{\rgn(\ell)} = \mathtt{B} \implies \trg{\rgn'(\ell)} = \mathtt{B} \text{ and }\\
    &\forall \src{v}\,\trg{w}.~\src{v} \sim_{\trg{(\rgn,m)}} \trg{w} \implies \src{v} \sim_{\trg{(\rgn',m')}} \trg{w}
  \end{align*}
\end{definition}
Then, correctness of our constructor implementations becomes:
\begin{definition}[Correctness of the implementation of a constructor in the presence of state]
  A constructor \(\src{C}\) of type \(\src{τ}\) is correctly implemented by \(\trg{\mathbb{C}_{\src{C}}}\) when, for any source value \(\src{C~v_1~…~v_n}\), any target expressions \(\trg{e_1,…,e_n}\), any \(\trg{m}\), any \(\trg{Σ}\), and any \(\trg{\rgn}\), if for every \(i\), \(\trg{(m,Σ, e_i) \rightarrow^* (m,Σ_i, w_i)}\)\footnote{We can generalize this (and we do it in our second compiler) to allow the \(\trg{e_i}\) to update the memory and accumulate the changes, but for ease of presentation we assume these expressions are pure for now.} for some \(\trg{w_i}\) with \(\src{v_i} \sim_{\trg{(\rgn,m)}} \trg{w_i}\), then there exist \(\trg{m'}\), \(\trg{Σ'}\), \(\trg{\rgn'}\), and \(\trg{w}\) such that:
  \[
    \trg{(m, Σ, \mathbb{C}_{\src{C}}\left(e_1,…,e_n\right)) \rightarrow^* (m', Σ', w)}
  \]
  with \(\src{C~v_1~…~v_n} \sim_{\trg{(\rgn', m')}} \trg{w}\), and with the condition that \((\trg{\rgn',m'})\) preserves \((\trg{\rgn,m})\).
\end{definition}
In this definition, one should see \(\trg{Σ'}\) as having accumulated all the changes from the \(\trg{Σ_i}\) together. In our concrete implementations, this is made possible by the fact that the \(\trg{Σ_i}\) introduce new bindings that are disjoint from each other (\ie each \(\trg{e_i}\) uses fresh local variables to store intermediate results).

We can extend the definition of correctness for custom functions in a similar manner.

In practice, to prove that worlds are preserved, we can prove the two following properties:
\usetagform{roman}
\begin{align}
  &\forall \mathtt{B}.~\mathtt{B} \neq \backend{\src{τ}} \implies \trg{(\rgn,m) ≤_{\normalcolor\mathtt{B}} (\rgn',m')} \\
  &\forall \src{v}\,\trg{w}.~ \src{v} \sim_{\trg{(\rgn, m)}} \trg{w} \implies \backend{\src{τ}} = \backend{\src{v}} \implies \src{v} \sim_{\trg{(\rgn',m')}} \trg{w}.
\end{align}
\usetagform{default}
Property (i) means that constructor implementations and custom functions must now produce new worlds that are future worlds for all other CIBs. This property implies that all values belonging to other CIBs still satisfy the value relation. Property (ii) means that constructor implementations and custom functions must also preserve the value relations for the CIB they belong to.

\section{Case Study: A Simple Compiler to Clight}\label{sec:compiler-clight}

\begin{figure*}[t]
\begin{minted}[escapeinside=@@]{rocq}
@\tikzmark{fs}@Fixpoint lower_exp @\(\trg{\mathbb{C}}\)@ @\(\trg{\mathbb{E}}\)@ @\(\src{e}\)@: option (statement * expr) :=
  match @\(\src{e}\)@ with
  | … => …
  | Constr @\(\src{τ}\)@ @\(\src{C}\)@ args =>
    '(sa, exs) <- map_fold (lower_exp @\(\trg{\mathbb{C}}\)@ @\(\trg{\mathbb{E}}\)@) args;;@\tikzmark{cl1}@
    '(sk, res_e) <- @\(\trg{\mathbb{C}_{\src{C}}}\)@ exs;;@\tikzmark{cl2}@
    Some (@\tikzmark{cbs}@sa · sk@\tikzmark{cbe}@, res_e)


  | Elim @\(\src{τ}\)@ scrut branches =>
    '(ss, scrut_e) <- lower_exp @\(\trg{\mathbb{C}}\)@ @\(\trg{\mathbb{E}}\)@ scrut;;@\tikzmark{el1}@
    brs <- lower_brs (lower_exp @\(\trg{\mathbb{C}}\)@ @\(\trg{\mathbb{E}}\)@) branches;;@\tikzmark{el2}@
    '(sbody, res_e) <- @\(\trg{\mathbb{E}^{\src{τ}}}\)@ scrut_e brs;;@\tikzmark{el3}@
    Some (@\tikzmark{ebs}@ss · sbody@\tikzmark{ebe}@, res_e)
    @\mbox{}@
\end{minted}
\begin{tikzpicture}[overlay,remember picture,
  hook/.style={->,line width=.5pt,rounded corners=2pt},
  box/.style={draw,line width=.4pt,rounded corners=2pt,anchor=north west,inner sep=2pt,
    font=\footnotesize,align=left,text width=\boxw-4pt}]
  \setmintedinline{fontsize=\footnotesize}
  \path let \p1=(pic cs:cl1), \p2=(pic cs:cl2), \p3=(pic cs:el1), \p4=(pic cs:el2),
    \p5=(pic cs:el3), \p6=(pic cs:fs) in
    \pgfextra{\pgfmathsetmacro\a{max(\x1,\x2,\x3,\x4,\x5)+14}\xdef\boxx{\a pt}%
      \pgfmathsetmacro\a{\x6+\textwidth-\a}\xdef\boxw{\a pt}};
  \draw[decorate,decoration={brace,mirror,amplitude=3pt}]
    ([yshift=-3pt]pic cs:cbs) -- ([yshift=-3pt]pic cs:cbe)
    node[midway,anchor=north west,xshift=-6pt,yshift=-4pt,font=\footnotesize,inner sep=0pt]
      {sequentially compose \mintinline{rocq}{sa} and \mintinline{rocq}{sk}};
  \draw[decorate,decoration={brace,mirror,amplitude=3pt}]
    ([yshift=-3pt]pic cs:ebs) -- ([yshift=-3pt]pic cs:ebe)
    node[midway,anchor=north west,xshift=-6pt,yshift=-4pt,font=\footnotesize,inner sep=0pt]
      {sequentially compose \mintinline{rocq}{ss} and \mintinline{rocq}{sbody}};
  \foreach \c/\k/\f/\j/\d in {c/1/1/1/{Compile the arguments then concatenate the statements into \mintinline{rocq}{sa}. Arguments' evaluation results are accessible through the expressions inside list \mintinline{rocq}{exs}.},
                               c/2/2/2/{Compile the constructor using the constructor implementation \(\trg{\mathbb{C}}\).},
                               e/1/1/1/{Compile the scrutinee.},
                               e/{2,3}/2/2/{Compile the branches of the match expression, and pass them to the eliminator implementation \(\trg{\mathbb{E}}\). Statement \mintinline{rocq}{sbody} selects the right branch based on \mintinline{rocq}{scrut_e} \emph{and} executes it, storing the result in \mintinline{rocq}{res_e}.}}{%
    \pgfmathtruncatemacro{\q}{\j-1}%
    \path let \p1=(pic cs:\c l\f) in \pgfextra{\pgfmathsetmacro\t{\y1+8.5}\xdef\boxy{\t pt}};
    \ifnum\j>1
      \path let \p1=(\c b\q.south) in \pgfextra{\pgfmathsetmacro\t{min(\boxy,\y1-3)}\xdef\boxy{\t pt}};
    \fi
    \node[box] (\c b\j) at (\boxx,\boxy) {\d};
    \foreach \l in \k {%
      \path let \p1=([shift={(2pt,2.5pt)}]pic cs:\c l\l), \p2=(\c b\j.north), \p3=(\c b\j.south) in
        \pgfextra{\pgfmathsetmacro\t{max(min(\y1,\y2-6),\y3+4)}\xdef\ty{\t pt}\xdef\fx{\x1}\xdef\fy{\y1}};
      \ifdim\ty=\fy \draw[hook] (\fx,\fy) -- (\boxx,\fy);
      \else \draw[hook] (\fx,\fy) -- (\boxx-6pt,\fy) |- (\boxx,\ty); \fi}}
\end{tikzpicture}
\caption{Compilation of expressions to Clight}\label{fig:lower-exp}
\end{figure*}

We have finally presented all the major components of our technique.
In this section and the next, we will describe two compilers that are instances of the technique, showing concretely what the informal mathematical description from the previous sections looks like, and we will discuss the CIBs we wrote for both of them.

Our first case study is a compiler from a functional language similar to \lambdaanf{} and targeting CompCert's Clight.
The goal was to model the last pass of CertiRocq and demonstrate how it could be parameterized to allow for custom CIBs.

Throughout this section, the code snippets we give are simplified and purged of details that would hinder comprehension; see the formal development for the full definitions and theorems.

\subsection{Setting}
The source language is a functional language with inductive types and pattern-matching.
As an additional interesting feature, the language has a notion of closures that capture a function name and a partial list of arguments, and does not have anonymous functions.
This is because our language models what \lambdaanf{} programs look like in CertiRocq after they have been closure-converted and hoisted.
These closures are treated by our compiler as a special case of inductive values, where closure application is the equivalent of pattern-matching.

Our target language is CompCert's Clight, a slightly simplified variant of C. Clight is stateful, taking the form of a local environment of variables and a memory, and makes a distinction between statements and expressions: statements can manipulate the state whether it is the environment of variables or the memory, whereas expressions are pure.
We use Clight's big-step semantics~\cite{Blazy_2009}, which is proved equivalent to the small-step one.

The function \mintinline{rocq}{lower_exp}, given in \Cref{fig:lower-exp}, is how our compiler compiles expressions.
Compiling an expression results in two components: a statement \mintinline{rocq}{s} and a Clight expression \mintinline{rocq}{res_e}: \mintinline[escapeinside=@@]{rocq}{lower_exp @\(\trg{\mathbb{C}}\)@ @\(\trg{\mathbb{E}}\)@ @\(\src{e}\)@ = Some (s, res_e)} means that compiling \(\src{e}\) resulted in the statement \mintinline{rocq}{s} and that after executing that statement, the result should be read using expression \mintinline{rocq}{res_e}.

The important rules, for constructors and eliminators, are described in \Cref{fig:lower-exp}. The other rules for compiling expressions are standard.

To compile functions, our compiler first checks whether a custom implementation is provided, and uses it if it is; otherwise, it compiles the body with \mintinline{rocq}{lower_exp}.

\subsection{The Concrete Behavioural Value Relation}
Let us now see how we instantiate the notions we described in \Cref{sec:key} and \Cref{sec:ext}.

We start by defining worlds:
\begin{minted}{rocq}
Variable CIB: Type.
Variable vcib: S.value -> CIB.
Hypothesis CIB_dec: forall k1 k2: CIB,
  {k1 = k2} + {k1 <> k2}.
Definition R := (block -> option CIB).
\end{minted}
Then, we define future worlds (\(\trg{≤_{\normalcolor\mathtt{B}}}\)) to be \mintinline{rocq}{wlek B}, and world preservation \mintinline{rocq}{wpres}:
\begin{minted}{rocq}
Definition wext (ℛ ℛ': R): Prop :=
  forall b k, ℛ b = Some k -> ℛ' b = Some k.
Definition wlek (k: CIB) (ℛ: R) (m: mem)
  (ℛ': R) (m': mem): Prop :=
    wext ℛ ℛ'
    /\ Mem.unchanged_on (fun b _ => ℛ b = Some k) m m'.
Definition wpres (ℛ: R) (m: mem) (ℛ': R) (m': mem): Prop :=
  wext ℛ ℛ' /\ forall v x, val_rel ℛ m v x -> val_rel ℛ' m' v x.
\end{minted}
We additionally have a notion of well-formed world (\mintinline{rocq}{Variable wf_world: R -> mem -> Prop.}), which can be instantiated by some CIBs to impose global invariants that must hold from the start of the execution, for instance on global variables.

We can now use these worlds to define the value relation in the manner described previously.
\anndecl{r:1}{1}{}\anndecl{r:2}{2}{}\anndecl{r:3}{3}{}%
\anndecl{r:4}{4}{}%
\begin{minted}[escapeinside=@@]{rocq}
Inductive val_rel: R -> mem -> S.value -> val -> Prop :=
| vr_constr: forall ℛ m @\src{τ}@ @\src{C}@ vs x ws,
    @\tikzmark{r1s}@val_casted x tvalp@\tikzmark{r1e}\annuline{1}{1}{r1}@ ->
    (* Invariant carried along *)
    (forall ℛ' m',
      wlek (vcib (Constr @\src{τ}@ @\src{C}@ vs)) ℛ m ℛ' m' ->
      @\tikzmark{r2s}@inv ℛ' m' (Constr @\src{τ}@ @\src{C}@ vs) x@\tikzmark{r2e}\annuline{2}{2}{r2}@) ->
    @\tikzmark{r3s}@Forall2 (val_rel ℛ m) vs ws@\tikzmark{r3e}\annuline{3}{3}{r3}@ ->
    (* Behavioural description of the values *)
    (forall ℛ' m',
      wlek (vcib (Constr @\src{τ}@ @\src{C}@ vs)) ℛ m ℛ' m' ->
      @\tikzmark{r4s}@elim_hit @\src{τ}@ @\src{C}@ (length vs) m' x ws@\tikzmark{r4e}\annuline{4}{4}{r4}@) ->
    val_rel ℛ m (Constr @\src{τ}@ @\src{C}@ vs) x.
\end{minted}
For constructors, part \cref{r:4} is the core of the behavioural value relation, where \mintinline{rocq}{elim_hit} is a predicate that describes taking the right branch of the pattern-matching, and which we give below.
Part \cref{r:2} is the intensional invariant that is stored inside the value relation and can be opened for reasoning about custom functions.
Part \cref{r:3} is the existence of the target arguments related to the source arguments.
Finally, part \cref{r:1} is a predicate that forces our target values to be castable to \mintinline{c}{void*}.

\mintinline{rocq}{elim_hit} is defined as follows:
\anndecl{e:1}{1}{}\anndecl{e:2}{2}{}\anndecl{e:3}{3}{}\anndecl{e:4}{4}{}%
\par\noindent\begin{minipage}{\linewidth}
\begin{minted}[escapeinside=@@]{rocq}
Definition elim_hit (@\src{τ}@: S.typename) (@\src{C}@: S.cname) (n: nat)
  (m: mem) (x: val) (ws: list val): Prop :=
  forall nbody scrut_e brs pre post binds sb eb sbody res_e le,
  @\tikzmark{e1s}\trg{\mathbb{E}^{\src{τ}}}@ scrut_e brs = Some (sbody, res_e)@\tikzmark{e1e}\annuline{1}{1}{e1}@ ->
  eval_expr ge le m scrut_e x ->
  brs = pre ++ (@\src{C}@, binds, (sb, eb)) :: post ->
  exists le0,
    @\tikzmark{e2s}@Forall2 (fun b w => le0 ! (snd b) = Some w) binds ws /\
    (forall j, ~ In j (map snd binds) -> le0 ! j = le ! j)@\tikzmark{e2e}\annrule{2}{2}{e2}@ /\
    (forall le' m' x',
      @\tikzmark{e3s}@exec_stmt ge le0 m sb E0 le' m' ->
      eval_expr ge le' m' eb x'@\tikzmark{e3e}\annrule{3}{3}{e3}@ ->
      exists le'',
        @\tikzmark{e4s}@exec_stmt ge le m sbody E0 le'' m' /\
        eval_expr ge le'' m' res_e x'@\tikzmark{e4e}\annrule{4}{4}{e4}@.
\end{minted}
\end{minipage}\par
and encodes 
\[
  \trg{(m', Σ, \mathbb{E}^{\src{τ}}\left(w,\comp{b_1}{},…,\comp{b_m}{}\right)) \rightarrow^{*} (m', Σ[\sfrac{w_1}{x_1},…,\sfrac{w_n}{x_n}], \comp{b_k}{})}
\]
in the language of Clight.
\mintinline{rocq}{x} is \(\trg{w}\).
The precondition \mintinline[escapeinside=@@]{rocq}{@\trg{\mathbb{E}^{\src{τ}}}@ scrut_e brs = Some (sbody, res_e)} \cref{e:1} says that the compilation of the pattern-matching succeeds and that after executing \mintinline{rocq}{sbody}, its result can be read in \mintinline{rocq}{res_e}.
The existentially quantified \mintinline{rocq}{le0} is a new environment of local variables, binding the arguments of the constructor to the right variables \cref{e:2}, and unchanged for other variables, like \(\trg{Σ[\sfrac{w_1}{x_1},…,\sfrac{w_n}{x_n}]}\).

Finally, the last conjunct of \mintinline{rocq}{elim_hit} is where most of the complexity of the definition lies.
It is made slightly more involved than the purely mathematical definition because we use Clight's big-step semantics, with which one cannot easily reason about intermediate states, unlike small-step semantics.
This last conjunct in the conclusion is our way of working around the issue, using continuations.
In essence, it says ``if \(\trg{(m', Σ[\sfrac{w_1}{x_1},…,\sfrac{w_n}{x_n}], \comp{b_k}{})}\), \ie the branch taken inside the match, evaluates to some resulting state \(\trg{(m'', Σ', w')}\) \cref{e:3}, then evaluating the entire pattern-match leads to the same result, read in \mintinline{rocq}{x'} \cref{e:4}.''

In our full development, there is an additional case in this definition, that of closures.
Our source closures can only point to named functions, and so we see them as a constructor with an argument being a function name, and the other arguments being values.
Then, we treat these closures exactly the same way as inductive values: one can provide a custom implementation for such closures and for their eliminator, which is closure application instead of pattern-matching.
Closure values are related when applying them (eliminating them) calls the right function and binds the values correctly.

\subsection{Correctness of the Compiler}
We are now in the position to state the compiler correctness theorem, as a forward simulation from the source to the target Clight:

\anndecl[1]{t:1}{1}{}\anndecl[0]{t:2}{2}{}\anndecl[2]{t:3}{3}{}%
\anndecl[3]{t:4}{4}{}\anndecl[7]{t:5}{5}{}\anndecl[4]{t:6}{6}{}%
\begin{minted}[escapeinside=@@,xleftmargin=1.2em]{rocq}
Theorem forward_sim:
  forall σ e v le ℛ m s res_e,
  @\tikzmark{t1s}@S.eval alloc_ok σ e v ->@\tikzmark{t1e}\annrule{1}{1}{t1}@
  @\tikzmark{t2s}@lower_exp @\(\trg{\mathbb{C}}\)@ @\(\trg{\mathbb{E}}\)@ e = Some (s, res_e) ->@\tikzmark{t2e}\annrule{0}{2}{t2}@
  @\tikzmark{t3s}@env_rel σ le ℛ m -> wf_world ℛ m ->@\tikzmark{t3e}\annrule{2}{3}{t3}@
  exists le' ℛ' m' x,
    @\tikzmark{t4s}@exec_stmt ge le m s E0 le' m' /\@\tikzmark{t4e}\annrule{3}{4}{t4}@
    @\tikzmark{t5s}@eval_expr ge le' m' res_e x /\
    val_rel ℛ' m' v x /\@\tikzmark{t5e}\annrule{7}{5}{t5}@
    @\tikzmark{t6s}@wf_world ℛ' m' /\ env_rel σ le' ℛ' m' /\
    wpres ℛ m ℛ' m'.@\tikzmark{t6e}\annrule{4}{6}{t6}@
\end{minted}

We start with a source evaluation of an expression \mintinline{rocq}{e}, under variable environment \mintinline{rocq}{σ}, giving \mintinline{rocq}{v} \cref{t:1}, and we consider the compilation of this expression, consisting of a statement \mintinline{rocq}{s} and an expression \mintinline{rocq}{res_e} \cref{t:2}.
Under a Clight local environment \mintinline{rocq}{le} that's related to \mintinline{rocq}{σ} and memory \mintinline{rocq}{m} that is well-formed \wrt the current assignment of block to CIB \cref{t:3}, compiler correctness states that executing the statement must succeed and result in a new local environment \mintinline{rocq}{le'} and a new memory \mintinline{rocq}{m'} \cref{t:4}, and in that new state evaluating \mintinline{rocq}{res_e} results in a value related to \mintinline{rocq}{v} \cref{t:5}.
For the proof by induction to hold, we require that after executing a compiled expression, the world is still well-formed, the relatedness of the environments is reestablished, and finally that we are in a new world that preserves the previous one \cref{t:6}.

To prove this theorem, we use the correctness of the CIBs, \ie the correctness of each constructor implementation and the correctness of custom functions.
For constructors, we define \mintinline{rocq}{constructor_correct} following the recipe described in \Cref{sec:mutable}: a constructor is correct when it builds a target value behaviourally related to the source value.
\anndecl[2]{u:1}{1}{}\anndecl[0]{u:2}{2}{}\anndecl[1]{u:3}{3}{}%
\anndecl[8]{u:4}{4}{}\anndecl[3]{u:5}{5}{}\anndecl[4]{u:6}{6}{}\anndecl[7]{u:7}{7}{}%
\begin{minted}[escapeinside=@@,xleftmargin=1.2em]{rocq}
Hypothesis constructor_correct:
  forall @\src{τ}@ @\src{C}@ exs s res_e le ℛ m vs xs,
  @\tikzmark{u1s}@@\(\trg{\mathbb{C}}\)@ @\src{τ}@ @\src{C}@ exs = Some (s, res_e) ->@\tikzmark{u1e}\annrule{2}{1}{u1}@
  @\tikzmark{u2s}@Forall2 (eval_expr ge le m) exs xs ->@\tikzmark{u2e}\annrule{0}{2}{u2}@
  @\tikzmark{u3s}@Forall2 (val_rel ℛ m) vs xs -> wf_world ℛ m ->@\tikzmark{u3e}\annrule{1}{3}{u3}@
  @\tikzmark{u4s}@alloc_ok @\src{τ}@ @\src{C}@ vs ->@\tikzmark{u4e}\annrule{8}{4}{u4}@
  exists le' ℛ' m' x,
    @\tikzmark{u5s}@exec_stmt ge le m s E0 le' m' /\@\tikzmark{u5e}\annrule{3}{5}{u5}@
    @\tikzmark{u6s}@eval_expr ge le' m' res_e x /\
    val_rel ℛ' m' (Constr @\src{τ}@ @\src{C}@ vs) x /\@\tikzmark{u6e}\annrule{4}{6}{u6}@
    @\tikzmark{u7s}@wf_world ℛ' m' /\ wpres ℛ m ℛ' m'.@\tikzmark{u7e}\annrule{7}{7}{u7}@
\end{minted}

We are applying the constructor to some expressions \mintinline{rocq}{exs} \cref{u:1}, that evaluate to values \cref{u:2} related to the source arguments in a well-formed world \cref{u:3}.
The compiled statement executes successfully \cref{u:5}, evaluating \mintinline{rocq}{res_e} results in a value related to the source value \cref{u:6}, and the new world is well-formed and preserves the previous one \cref{u:7}.

There is one interesting addition: \mintinline{rocq}{alloc_ok} \cref{u:4}.
In Clight, it might not always be possible to allocate a value.
For instance, a CIB could decide to represent the arguments of a constructor as a single array containing a pointer to each argument.
This is perfectly valid, except if the constructor expects more than \texttt{max\_int} arguments: in that case, it is not possible to store all the arguments in this array.

To handle that case, CIBs must supply an \mintinline{rocq}{alloc_ok} predicate that holds when it is fine to allocate the value.
This predicate is then used in the source semantics, so that there are no source executions that build values that could not possibly be built by the CIB.
This approach follows the way CompCertMC~\cite{Wang_2019} parameterizes the source semantics of Clight by the size of the stack, that can only be obtained in the target.

\subsection{Our CIBs}
We have built for this compiler four different CIBs.

The first, \texttt{Default}, uses a boxed representation in the style of CertiRocq: constructors are a C struct containing both a tag identifying the constructor, and pointers to the arguments.
This representation can encode any type, and in the semantics of Clight, never fails, so the \texttt{Default} CIB doesn't impose any condition on what can be allocated: \mintinline{rocq}{alloc_ok} is unconditionally true.
The CIB uses the invariant defined by
\begin{minted}[escapeinside=@@]{rocq}
Definition boxed_inv (ℛ: R) (m: mem)
  (v: S.value) (x: val): Prop :=
  match v with
  | Constr @\src{τ}@ @\src{C}@ vs =>
    exists b xs,
      x = Vptr b Ptrofs.zero /\
      ℛ b = Some Default /\
      Mem.load Mptr m b (slot_at Ptrofs.zero 0)
        = Some (tagval @\src{τ}@ @\src{C}@) /\
      mfields m b Ptrofs.zero 0 xs /\
      length xs = length vs
  | _ => False
  end.
\end{minted}
which can be read as follows: \mintinline{rocq}{x} represents \mintinline[escapeinside=@@]{rocq}{Constr @\src{τ}@ @\src{C}@ vs} when it is a pointer to block \mintinline{rocq}{b} with offset \mintinline{rocq}{zero}, that this block belongs to CIB \texttt{Default}, that this block contains at offset 0 the value corresponding to constructor \(\src{C}\), \mintinline[escapeinside=@@]{rocq}{tagval @\src{τ}@ @\src{C}@}, and that the rest of the block contains the values \mintinline{rocq}{xs} (\mintinline{rocq}{mfields m b Ptrofs.zero 0 xs}).

Our second CIB is the \texttt{Char} CIB, which packs the \mintinline{rocq}{ascii} type into a single primitive integer. \texttt{Char} is formulated as a functor: it is to be combined with another CIB that handles the other types, for instance \texttt{Default}.
Its representational invariant is simple:
\begin{minted}{rocq}
Definition inv_char (v: S.value) (x: val): Prop :=
  match v with
  | Constr "ascii" _ vs =>
    x = Vlong (Int64.repr (charval vs))
  | _ => True
  end.
\end{minted}
It can be read as saying that \mintinline{rocq}{x} represents an \mintinline{rocq}{ascii} when it is a single integer containing the packed representation of the ASCII character (\mintinline{rocq}{Int64.repr (charval vs)}).

Our third CIB is called \texttt{Array}, and it encodes \mintinline{rocq}{list} as an array that interleaves the length of the remaining list, and the actual content of the list.
Its representational invariant, which we do not reproduce here, describes explicitly this structure and the fact that the remaining length of the list is kept.
Thanks to this invariant, we are able to prove that an efficient implementation of \mintinline{rocq}{length} that doesn't traverse the list is correct.

Finally, the last CIB \texttt{Alloc} implements a very basic custom allocator: it allocates a large block of memory, and creates new values by bumping an offset inside the block.
This CIB can manage all types, like \texttt{Default}.

To demonstrate these CIBs and how they combine, we have built a simple example of a program that sorts a list of ASCII characters.
We have compiled this program with several parameterizations of our compiler: first with only the \texttt{Default} CIB, then with the \texttt{Char} CIB combined with \texttt{Default} for the rest, and then with the \texttt{Array} CIB, combined with the \texttt{Char} CIB and the \texttt{Default} CIB for the rest.

\section{Case Study: Verified Extraction from Rocq to Malfunction}\label{sec:compiler-mf}
We have also applied our technique to the verified extraction pipeline from Rocq to Malfunction developed by Forster \etal~\cite{Forster_2024}.
Our formal development follows the methodology described in this paper, and the definitions are very similar to those described in \Cref{sec:compiler-clight}.

The main difference in this line of work is that we have to generalize the definition of the correctness of constructors slightly.
\anndecl[0]{k:1}{1}{}\anndecl[7]{k:2}{2}{}\anndecl[1]{k:3}{3}{}%
\anndecl[3]{k:4}{4}{}\anndecl[4]{k:5}{5}{}\anndecl[7]{k:6}{6}{}%
\begin{minted}[escapeinside=@@,xleftmargin=1.2em]{rocq}
Hypothesis constructor_correct:
  forall locals i m es args xs ℛ h ℛn hn,
  @\tikzmark{k1s}@Forall2_acc (eval locals) h es hn xs ->@\tikzmark{k1e}\annrule{0}{1}{k1}@
  @\tikzmark{k2s}@wpres ℛ h ℛn hn ->@\tikzmark{k2e}\annrule{7}{2}{k2}@
  @\tikzmark{k3s}@Forall2 (val_rel ℛn hn) args xs ->@\tikzmark{k3e}\annrule{1}{3}{k3}@
  exists ℛ' h' x,
    @\tikzmark{k4s}@eval locals h (@\(\trg{\mathbb{C}}\)@ i m es) h' x /\@\tikzmark{k4e}\annrule{3}{4}{k4}@
    @\tikzmark{k5s}@val_rel ℛ' h' (vConstruct i m args) x /\@\tikzmark{k5e}\annrule{4}{5}{k5}@
    @\tikzmark{k6s}@wpres ℛn hn ℛ' h'.@\tikzmark{k6e}\annrule{7}{6}{k6}@
\end{minted}
Indeed, in Clight, the expressions that are passed to the constructors are pure (they are temporary variables containing the results), but in Malfunction, they are arbitrary terms, including terms that can mutate the heap.
We must then accumulate the changes to the heap when evaluating these arguments \cref{k:1}, resulting in a new world \mintinline{rocq}{ℛn} with a new heap \mintinline{rocq}{hn} \cref{k:2}.
Otherwise, this definition is similar to the two previous ones: \cref{k:3} requires that the arguments are related; and a constructor is correct when it produces a new heap and a resulting value \mintinline{rocq}{x} \cref{k:4}, which is related to the source constructor \cref{k:5}, and worlds are preserved \cref{k:6}.

For this compiler, we implement two CIBs: the \texttt{Default} one, which is exactly what the former pipeline was implementing, and a \texttt{HashCons} one, which is a very basic form of hash-consing for a very simple type.

The \texttt{Default} CIB's most interesting part is its representational invariant:
\begin{minted}{rocq}
Definition dinv `{Heap} (Σ : EAst.global_declarations)
  : R -> heap -> value -> mf_value -> Prop :=
  fun _ _ v x => no_clos v -> x = compile_value_mf Σ v.
\end{minted}
It states that source values containing no closures are compiled exactly according to the representational characterization from \Cref{sec:background}.
This means that from our behavioural characterization of compiler correctness, we can recover the former theorem.
Closures are excluded because they are handled neither by the former theorem of \RTM, nor by our current theorem.

The \texttt{HashCons} CIB is a very simple CIB: it manages the inductive type \mintinline{rocq}{Inductive t := Red | Blue | Green} using hash-consing, meaning it only ever allocates at most 3 values of this type.
Obviously, proper hash-consing would be more difficult to implement and verify, but this simple CIB already demonstrates that our framework lets us implement CIBs that make use of the mutable heap.
This was important to do, because the \texttt{Default} CIB does not make use of the mutable heap at all (it does not even allocate on the heap), a fact that used to be reflected in the former correctness statement.
This is not the case anymore: our new correctness statement allows implementations that mutate the heap.

Otherwise, we keep most of the limitations of \RTM, including the absence of lazy terms.
We have not done so yet, but we are hoping that our technique could offer enough flexibility to be able to efficiently implement lazy and force as thunks stored on the heap; we leave this for future work.

\section{Rocq Development}
Our development can be found at \url{https://github.com/epfl-systemf/compilation-modulo-custom-type} and on Zenodo~\cite{thibault_2026_24555830}.

It contains the two case studies described in the paper.
The \texttt{README.md} file contains installation instructions, as well as pointers mapping claims from the paper to definitions, theorems, and proofs in the artifact.

\section{Related Work}\label{sec:related}
\subsubsection*{Compositional Compiler Correctness}
The way we state the correctness of our compiler is inspired by a long line of work on building compositional compilers, starting from seminal work by Benton~\cite{Benton_2006,Benton_2007,Benton_Tabareau_2009,Benton_2009}.
Benton explicitly aims at ``[allowing] low-level programs that extensionally get the right answers, whilst intensionally using any means necessary''.
Further improvements~\cite{Hur_2011,Hur_2012,Neis_2015,Stewart_2015} focus on tackling harder and harder problems: targeting more realistic languages, reasoning about local state, obtaining more flexibility and verticality (for multi-pass compilers), and finally applying these techniques to CompCert.
Related is also the research on semantic typing~\cite{Timany_2024}, which captures the idea that types are not mere syntactic properties but actually semantic properties.

In this line of work, compositional correctness is achieved using the technique of logical relations.
The idea behind logical relations is to define relations between values of ground types that characterize what it means for two values to be equivalent, and then extend it to more complex types.
In particular, two functions are logically related when they take logically-related arguments to logically-related return values, and this can be extended to eliminators.

These various works do not however go as far as us in making the extensional behaviours matter, because their logical relations for ground types are still intensional: for instance, Benton and Hur~\cite{Benton_2009}'s logical relation forces \(0\) in their target to be related to the source \(\mathtt{false}\), all non-zero integers to be related to the source \(\mathtt{true}\), and structurally all source pairs to be related to target pairs recursively.
What they do succeed at is allowing target code that cannot be expressed at all in the source (for instance, code using references) to implement source functions.
In that sense, Benton \etal succeed at allowing custom function implementations, but they do not allow custom type implementations.

Our work differs in that we do not take the value relation for inductive types as the primitive relation; instead, we take the eliminators (or rather, their behaviour) as the ground truth for what it means for values to be related.
This is what allows us to change type representations.

\subsubsection*{Interoperability and Verified FFI}
We see our work as a way to allow users to use low-level features of the target language that are ignored by the compiler, and as such our work can be seen as enabling interoperability between high-level and low-level languages and providing a lightweight foreign function interface (FFI).

The field of multi-language semantics~\cite{Matthews_2007} studies the interactions between different languages.
However, unlike most works in that field, we are not in an adversarial setting: our goal is to justify optimizations, not protect against potential low-level ill-mannered programs.

Cito~\cite{Wang_2014} has similar goals as ours, but via different methods.
Cito is a compiler whose source language contains abstract datatypes that are only axiomatically specified.
Then, Cito's output can be linked with any piece of hand-written code that is proved to implement these datatypes.
This is possible because source programs cannot ever inspect these datatypes, since they are abstract, and they only interact with them via axiomatized interfaces.
On the contrary, all of our types are concrete and directly manipulated by the generated code, not through function calls.

Finally, VeriFFI~\cite{Korkut_2025} aims at building an FFI between Rocq and C via the CertiRocq pipeline.
More precisely, they augment CertiRocq with the ability to generate glue code that can be used by foreign C code to manipulate Rocq datatypes.
In parallel, they demonstrate how to verify mixed C-Rocq programs: the C functions ought to be functionally specified in Rocq; these specifications are converted to VST~\cite{Appel_2012} specifications; and the C code must then be verified against these specifications, using the glue code's specifications.
VeriFFI supports binding an axiomatization of primitive integers to C primitive integers; however, VeriFFI does not support custom data type representations for existing inductive types.

\section{Limitations, Discussion, and Future Work}\label{sec:discussion}

In this work, we propose a novel way to structure a compiler to allow verified custom type and function implementations.
We have demonstrated that this technique works on two relatively simple compilers, but we have not fully integrated the work within a formally verified extraction pipeline, for both theoretical and practical reasons.

On the theory side, our technique cannot be used to implement all types that we might want to customize, in the presence of dependent types.
Indeed, consider the Rocq type \mintinline{rocq}{uint64 := {n: nat | n < 2^64}}.
This type can be represented by a primitive integer, but when it reaches our compiler, the dependent types have been erased already.
This means the only thing our compiler sees is the type \mintinline{rocq}{nat}, which cannot be properly represented by primitive integers.
To solve this issue, we would need a way to keep this information around for use in the last pass, or we would need to parameterize the entire multi-pass compiler with custom implementations; it is unclear how our technique applies to multi-pass compilers.
One solution would be to build all the passes of such compiler in the way we describe here: our compiler correctness theorem does vertically compose.
However, adapting an existing compiler to use our technique might require non-trivial effort to restructure the compiler and adapt the proofs.

We have also found, in CompCert, an extraction pattern that our technique does not support.
CompCert needs to iterate an analysis until finding a fixpoint.
However, it is not possible to write such a function in Rocq, so instead CompCert uses an \mintinline{rocq}{iterate} function that takes fuel, and returns \mintinline{rocq}{None} when running out of fuel.
CompCert's theorem is conditioned on this analysis terminating, so this is not a problem: if the (unfueled) analysis would terminate, then there is some amount of fuel that is enough to run the (fueled) analysis fully.
On the other hand, if the unfueled analysis diverges, then no matter what amount of fuel is used, the fueled one always returns \mintinline{rocq}{None}.
Following this observation, CompCert extracts the fueled \mintinline{rocq}{iterate} to an unfueled one, and this is safe for CompCert's purpose.
Our technique does not allow for this kind of custom function extraction.
To allow for that, one would need to incorporate more semantic reasoning in our framework, because what justifies the extraction is really CompCert's setting.

On the more practical side, we would like to integrate our compilers in some of the existing verified extraction pipelines, and we consider it important future work.
For this, we need to solve several usability issues, such as designing a practical way for users to create and integrate new CIBs in the pipeline.

Finally, our example CIBs are still very simple, and we wish to continue developing some of them.
We see two promising areas: the first would be to follow the example of CertiRocq and develop a garbage collector.
The second would be to develop CIBs that support Rocq's primitive arrays, that are implemented under-the-hood with mutation.

\section*{AI Usage}
All of the ideas described in the paper are ours. All the prose in the paper is ours. We have only used GenAI tools to help with LaTeX programming (figures, debugging) and spellchecking, but never for any kind of writing in the paper.

In the compiler to Clight, we have used GenAI tools to finish some proofs, clean up code, and to help with some of the CIBs.
The Rocq to Malfunction extension was developed almost entirely with GenAI tools, under close supervision: we gave an LLM an overview of the technique and the other development, and tasked it with applying our technique to this compiler.

\begin{acks}
  We thank the anonymous reviewers for their helpful feedback.
  This research is supported by armasuisse Science and Technology.
\end{acks}

\bibliographystyle{ACM-Reference-Format}
\bibliography{paper}

\end{document}